\documentclass[journal]{IEEEtran}
\usepackage[T1]{fontenc}
\usepackage[utf8]{inputenc}
\usepackage{textcomp}
\usepackage{graphicx}
\usepackage{booktabs}
\usepackage{tabularx}
\usepackage{array}
\usepackage{xcolor}
\usepackage{url}
\usepackage{xurl}
\usepackage{cite}

\begin{document}
\title{Real Revenue, Not Yet Advantage: A Three-Lens Assessment of Quantum Computing’s Commercial Readiness}
\author{Ming-Fong~Sie%
\thanks{This work has been submitted to the IEEE for possible publication. Copyright may be transferred without notice, after which this version may no longer be accessible.}%
\thanks{M.-F. Sie is with the Master Program in Intelligent Computing and Big Data, Chung Yuan Christian University, Taoyuan City 320314, Taiwan (e-mail: mingfong@cycu.edu.tw; ORCID: 0009-0006-8735-9332).}}
\maketitle

\begin{abstract}
Quantum computing attracts record public funding and capital-market attention, yet managers lack a consistent way to judge how close the technology is to delivering commercial value. Existing readiness frameworks rely on coarse readiness levels, and even logical-qubit counts are not comparable unless the type of error correction is reported. This article proposes a three-lens readiness framework that combines technical evidence (logical qubits, code distance, error-correction type, and use of postselection), application evidence (the strength of evidence for quantum speedup by problem class), and business evidence (revenue classified by buyer purpose, contracted backlog, and cash runway). Applying the framework to seven publicly listed pure-play quantum computing firms and to U.S. government programs as of early December 2026, we find that quantum revenue is real but not yet advantage-driven. Firms define commercial revenue inconsistently; once revenue is reclassified by why customers pay, government procurement, research systems, and exploratory enterprise budgets dominate, while disclosed production use remains marginal. The largest logical-qubit demonstrations all rely on postselection or error detection. The firms hold about US\$7.8 billion in cash, roughly three years at current burn rates: enough to reach the fault-tolerance milestones vendors target for around 2029, but not to bridge the gap to scaled commercial revenue, which is unlikely before the 2030s. Governments are filling this gap in two distinct roles, as lead buyers and, since 2026, as equity investors. We offer a vendor-claim checklist for technology managers, implications for policymakers facing a 2030–2033 funding gap, and guidance on post-quantum cryptography migration, whose timing should no longer be tied to quantum hardware milestones.
\end{abstract}


\section*{Managerial Relevance Statement}
Technology managers are being asked to make quantum decisions, such as whether to fund pilots, which vendors to engage, and when to migrate cryptography, on the basis of headline qubit counts and market forecasts that do not measure readiness. This article gives managers three practical tools. First, a three-lens framework that separates technical, application, and business evidence and places vendors on a readiness matrix. Second, a ten-question checklist for evaluating vendor claims, which we apply to four recent announcements to show how logical-qubit and revenue claims should be read. Third, evidence-based timing guidance: exploratory, cloud-based engagement is appropriate today; large production commitments should wait for demonstrated fault tolerance; and post-quantum cryptography migration should start now, because recent AI-assisted cryptanalysis has decoupled its urgency from quantum hardware timelines. For policymakers and investors, the article identifies a 2030–2033 funding gap between expected fault-tolerance milestones and scaled commercial revenue.

\section{Introduction}

Quantum computing entered late 2026 with unprecedented momentum. The number of U.S.-listed pure-play quantum companies rose from four to ten within a year; the U.S. Department of Commerce signed letters of intent worth US\$2.013 billion with nine quantum firms in a single month \cite{chips}; and McKinsey raised the lower bound of its 2035 quantum computing revenue forecast to a range of US\$43–71 billion \cite{mck}. Vendors announce ever-larger qubit counts, and the term “logical qubit” has moved from research papers into press releases.

The observable commercial evidence tells a more modest story. Global quantum market revenue was about US\$1.9 billion in 2025, of which quantum computing accounted for about US\$1.4 billion \cite{qedc}. The seven listed pure-play quantum computing firms analyzed here reported combined third-quarter 2026 revenue of about US\$209 million, but roughly 40\% of it came from a semiconductor foundry acquired by one firm; the other six together reported about US\$36 million. No firm has yet shown that a customer pays because a quantum computer outperforms the best classical alternative on a business problem.

For managers, the gap between headlines and evidence creates practical problems. Should an organization fund quantum pilots now, wait, or ignore the field? Which vendor claims deserve trust? When should cryptographic migration begin? Existing guidance answers these questions with technology readiness levels or survey-based maturity models. These are useful for orientation but too coarse to distinguish, for example, a logical qubit that only detects errors from one that corrects them in real time.

This article asks how close quantum computing is to delivering commercial value and which indicators managers should use to judge it. We answer by proposing a three-lens readiness framework, covering technical, application, and business evidence, and by applying it to public filings, peer-reviewed results, and government programs as of early December 2026.

The article makes four contributions. First, it documents that listed quantum firms define “commercial” revenue inconsistently: one counts universities as commercial customers, and another reports that all its revenue comes from commercial contracts while its buyers are publicly funded supercomputing centers. Reported commercial shares therefore cannot be read as enterprise demand. Second, it shows that even logical-qubit counts are not comparable, because the largest demonstrations reported to date rely on postselection or error detection; code distance, error-correction type, and postselection must be reported together. Third, it reclassifies revenue by buyer purpose using explicit classification rules, an upper-bound check, and documented supplementary data, providing a transparent and reproducible version of an analysis that has so far appeared mainly in industry commentary. Fourth, it distinguishes the two roles that governments now play, lead buyer and equity investor, and identifies a funding gap between the fault-tolerance milestones vendors target for around 2029 and scaled commercial revenue.

\section{Prior Work and the Gap}

Research relevant to quantum computing commercialization falls into three streams.

The first stream consists of reviews and adoption studies in the engineering management literature. Bhasin and Tripathi combined a literature review with expert interviews to identify barriers to adoption and strategies to address them \cite{bhasin}; Sood and Pooja reviewed a decade of quantum computing research \cite{sood}; and Gercek and Seskir examined the societal divides that quantum technologies may create \cite{gercek}. These studies establish the field’s relevance to engineering management, but they predate the 2026 wave of public listings and do not analyze firm-level commercial evidence.

The second stream proposes readiness frameworks. Purohit et al. complemented technology readiness levels with quantum commercial readiness levels \cite{purohit}; Teitsma et al. proposed organizational readiness levels for adopters \cite{teitsma}; a 2026 bibliometric review mapped business applications together with execution constraints such as hardware readiness, cost, and talent \cite{qcsa}; and the OECD framed business readiness as exploratory capability building constrained by technical immaturity, unclear use cases, cost, and talent shortages \cite{oecd}. California Management Review recently offered leaders practical preparation steps \cite{cmr}. These frameworks either assign coarse levels or take the adopter’s perspective. None operationalizes technical readiness through error-correction evidence or tests commercial readiness against disclosed revenue.

The third stream is grey literature. Consulting reports \cite{mck}, industry censuses \cite{qedc}, and commentary \cite{atlas} provide timely market estimates and, increasingly, filing-based scrutiny of who pays quantum firms. They are valuable but rarely disclose coding rules or data, and some are produced by vendors with an interest in the conclusions.

This article sits at the intersection of these streams (Table I). Unlike level-based frameworks, it uses measurable error-correction indicators; unlike adopter-side studies, it examines the supply side through disclosed revenue; and unlike grey literature, it documents its classification rules and data.

\begin{table*}[!t]
\centering
\caption{Positioning Relative to Prior Work}
\footnotesize
\begin{tabularx}{\textwidth}{>{\raggedright\arraybackslash\hsize=0.923\hsize}X>{\raggedright\arraybackslash\hsize=0.923\hsize}X>{\raggedright\arraybackslash\hsize=0.923\hsize}X>{\raggedright\arraybackslash\hsize=1.231\hsize}X}
\toprule
\textbf{Study} & \textbf{Focus} & \textbf{Evidence} & \textbf{Difference from this article} \\
\midrule
Bhasin and Tripathi \cite{bhasin} & Adoption barriers and strategies & Literature review and expert interviews & No firm-level commercial evidence \\
Sood and Pooja \cite{sood} & Research trends & Literature review & No commercial evidence \\
Purohit et al. \cite{purohit} & Technology and commercial readiness levels & Conceptual & Coarse levels; no error-correction indicators \\
Teitsma et al. \cite{teitsma}; Sarin et al. \cite{qcsa}; OECD \cite{oecd} & Adopter and organizational readiness & Conceptual, bibliometric, and policy survey & Demand side; no supply-side revenue analysis \\
Gercek and Seskir \cite{gercek} & Societal divides & Conceptual & Different research question \\
Consulting and industry reports \cite{mck,qedc,atlas} & Market size, adoption, filings & Proprietary surveys and filings & Coding rules and data rarely disclosed \\
This article & Commercial readiness & Filings, peer-reviewed results, policy documents & Error-correction indicators; purpose-based revenue classification; documented data \\
\bottomrule
\end{tabularx}
\end{table*}

\section{What Managers Need to Know}

\subsection{Physical Versus Logical Qubits}

A physical qubit is the hardware element that stores quantum information, such as a superconducting circuit, a trapped ion, a neutral atom, or a photon. Physical qubits are noisy: today’s best two-qubit operations fail roughly once in a thousand to once in ten thousand attempts, while useful algorithms require billions of reliable operations. Physical qubits must therefore be combined into logical qubits through quantum error correction. An analogy helps: physical qubits are raw ingredients, and a logical qubit is the finished dish. How many ingredients a dish requires, how robust the recipe is, and whether the kitchen fixes mistakes as they happen or simply discards spoiled dishes all matter.

These three questions correspond to three indicators. The encoding rate is the number of physical qubits per logical qubit. The code distance d measures how many errors a code can handle: a distance-2 code can detect but not correct a single error, while codes of distance 3 or more can correct errors. The logical error rate must fall below the physical error rate for encoding to help, and in a scalable architecture it should fall further as distance increases, a regime known as operating below threshold. A fourth indicator is often omitted from announcements: whether results rely on postselection, that is, discarding runs in which an error was detected. Postselection improves reported fidelity, but the share of discarded runs grows with circuit size, so it cannot substitute for active correction at scale.

\subsection{Hardware Modalities at a Glance}

No hardware platform currently dominates; each trades one weakness for one strength (Table II). Superconducting qubits are fast but short-lived and require extensive wiring inside dilution refrigerators. Trapped ions offer the highest fidelities and all-to-all connectivity but operate roughly a thousand times more slowly. Neutral atoms support the largest arrays but also run slowly and lose atoms during operation. Photonic systems network naturally but suffer from photon loss. Silicon spin qubits reuse semiconductor manufacturing but remain at around ten qubits. Quantum annealers, which are already sold commercially, are limited to Ising-type problems, mainly optimization, sampling, and the simulation of magnetic materials, and are not general-purpose quantum computers. A common trend across platforms is to make errors announce themselves, through dual-rail encoding, erasure conversion, or heralded fusion, because errors whose location is known are far cheaper to correct.

\begin{table*}[!t]
\centering
\caption{Hardware Modalities and the Sampled Firms}
\footnotesize
\begin{tabularx}{\textwidth}{>{\raggedright\arraybackslash\hsize=0.857\hsize}X>{\raggedright\arraybackslash\hsize=1.143\hsize}X>{\raggedright\arraybackslash\hsize=1.143\hsize}X>{\raggedright\arraybackslash\hsize=0.857\hsize}X}
\toprule
\textbf{Modality} & \textbf{Main strength} & \textbf{Main bottleneck} & \textbf{Sampled firms} \\
\midrule
Superconducting & Fastest gates; mature ecosystem & Wiring and heat; frequency crowding & Rigetti, IQM, D-Wave (gate model) \\
Trapped ion & Highest fidelity; all-to-all connectivity & Slow gates; limited parallelism & IonQ, Quantinuum \\
Neutral atom & Largest arrays; reconfigurable connectivity & Atom loss; slow cycle time & Infleqtion \\
Photonic & Networking; silicon-photonics manufacturing & Photon loss & Xanadu \\
Quantum annealing & Most physical qubits; commercially available & Not universal; limited to Ising-type problems & D-Wave \\
Silicon spin; topological & CMOS compatibility; hardware-level protection & Small scale; contested existence of topological qubits & None listed \\
\bottomrule
\end{tabularx}
\end{table*}

\subsection{Three Levels of Advantage}

Announcements of quantum advantage refer to three different things. Quantum supremacy denotes outperforming classical computers on a contrived task with no practical value, as in Google’s 2019 random-circuit sampling experiment. Verifiable quantum advantage denotes producing a reproducible physical quantity that classical computers cannot compute efficiently and that can, in principle, be cross-checked; Google reported such a result in 2025 \cite{googleotoc}. Commercial advantage denotes solving a problem that customers pay for at lower total cost than the best classical alternative, including data input and output. No firm has demonstrated commercial advantage. Managers should first ask which level a claim refers to.

\section{A Three-Lens Readiness Framework}

The framework evaluates readiness through three lenses, each with ordinal levels defined by observable evidence (Table III). The levels are deliberately conservative: a claim advances a level only when the named evidence has been disclosed in peer-reviewed work, preprints, or regulatory filings.

The technical lens asks whether a platform can produce reliable logical qubits. Level T0 covers physical qubits without encoding. T1 covers error detection, including distance-2 codes and demonstrations whose headline results depend on postselection. T2 covers error-corrected logical qubits of distance 3 or more operated with active correction at small scale. T3 requires below-threshold operation, meaning logical error rates that decrease as code distance increases, without postselection. T4 requires fault-tolerant logical operations at a scale relevant to applications, on the order of a hundred logical qubits and a million logical operations.

The application lens asks how strong the evidence is that quantum computers will outperform classical ones on a problem class. A0 indicates no credible evidence of speedup over the best classical methods. A1 indicates speedups that are conditional or likely to be offset by error-correction overhead \cite{babbush,tang}. A2 indicates strong theoretical evidence of superpolynomial speedup that awaits fault-tolerant hardware. A3 indicates a superpolynomial speedup over the best known classical algorithms for a problem widely believed to be classically hard.

The business lens asks why customers pay. B0 indicates revenue dominated by government procurement and research systems. B1 indicates material revenue from exploratory enterprise budgets such as pilots and cloud access. B2 indicates recurring revenue from enterprise production use at a material share of total revenue. B3 indicates production revenue justified by documented advantage over classical alternatives.

The framework’s output is a readiness matrix (Fig. 1) that places each firm on the technical and business lenses; the application lens is assessed by problem class (Table V) and read alongside the matrix. Commercial readiness requires progress on all three lenses at once: a firm at T3 that targets only A0 applications, or a firm with B2 revenue that relies on classical post-processing, is not yet commercially ready.

\begin{table*}[!t]
\centering
\caption{Readiness Levels by Lens}
\footnotesize
\begin{tabularx}{\textwidth}{>{\raggedright\arraybackslash\hsize=0.571\hsize}X>{\raggedright\arraybackslash\hsize=1.143\hsize}X>{\raggedright\arraybackslash\hsize=1.143\hsize}X>{\raggedright\arraybackslash\hsize=1.143\hsize}X}
\toprule
\textbf{Level} & \textbf{Technical lens} & \textbf{Application lens} & \textbf{Business lens} \\
\midrule
0 & T0: Physical qubits only & A0: No credible evidence of speedup & B0: Government and research revenue dominate \\
1 & T1: Error detection or postselected logical qubits & A1: Conditional speedup, likely offset by overhead & B1: Material exploratory enterprise revenue \\
2 & T2: Active correction, d $\geq$ 3, small scale & A2: Strong theoretical evidence; awaits fault tolerance & B2: Recurring production revenue at material share \\
3 & T3: Below threshold without postselection & A3: Superpolynomial speedup over best known classical algorithms & B3: Production revenue justified by documented advantage \\
4 & T4: Fault-tolerant operations at application scale & — & — \\
\bottomrule
\end{tabularx}
\end{table*}

\begin{figure*}[!t]
\centering
\includegraphics[width=0.85\textwidth]{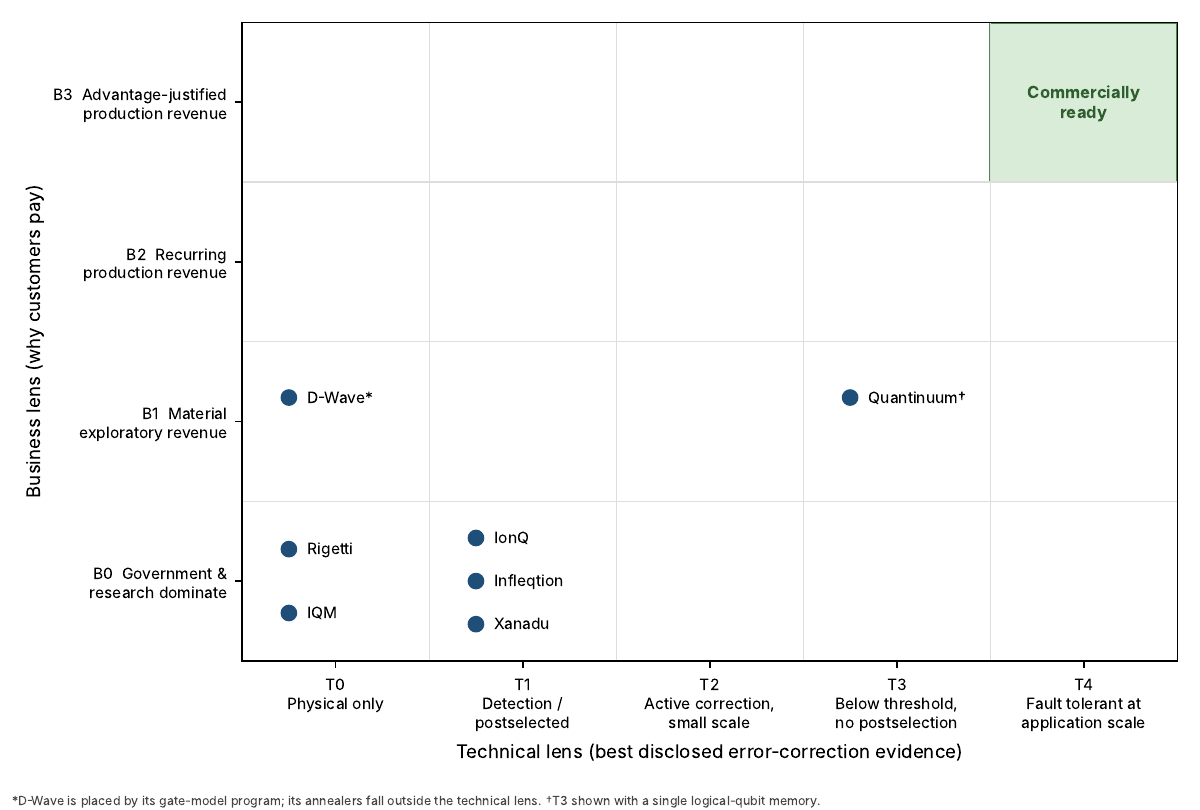}
\caption{Readiness matrix of the seven sampled firms, placed by best disclosed technical evidence and dominant revenue category as of December 2026. Placements for IonQ and Xanadu rely on company-reported demonstrations; T3 has so far been reached only with single logical-qubit memories.}
\label{fig:matrix}
\end{figure*}

\section{Data and Method}

\subsection{Sample}

The sample comprises the seven publicly listed pure-play quantum computing firms that filed quarterly or interim financial reports for the third quarter of 2026: IonQ, Quantinuum, D-Wave Quantum, Rigetti Computing, Infleqtion, IQM Quantum Computers, and Xanadu Quantum Technologies. We exclude listed firms without revenue or with insufficient disclosure, large technology companies that do not report quantum results separately (IBM, Google, and Microsoft), and private firms. Technical evidence from organizations outside the sample, such as Google and the Harvard–\allowbreak MIT–\allowbreak QuEra collaboration, is used only to benchmark the technical lens. Business conclusions therefore apply to listed pure-play firms, not to the industry as a whole.

\subsection{Sources}

Financial data come from Forms 8-K, 10-Q, and 6-K, IPO prospectuses, and earnings-call transcripts. Technical data come primarily from peer-reviewed papers and preprints; vendor announcements are used only when no paper exists and are labeled as such. Policy data come from U.S. Department of Commerce, DARPA, and joint agency statements. The data cutoff is December 8, 2026. Financial figures refer to the quarter ended September 30, 2026, unless otherwise stated.

\subsection{Purpose-Based Revenue Classification}

Revenue is classified by the purpose for which the customer pays, using six categories: (A) government and sovereign procurement, including defense and national laboratories; (B) research use by universities and research institutes; (C) enterprise exploration, including pilots, proofs of concept, cloud access, and training; (D) enterprise production use, where a firm discloses that results are used in day-to-day operations; (N) non-quantum revenue from acquired businesses; and (U) items that cannot be classified. Because firms disclose revenue by customer only partially, we identify the payers and contracts named in third-quarter 2026 filings and earnings materials and report the dominant categories for each firm rather than allocating every dollar.

Four rules govern classification. First, each assignment is based on primary documents, and the source of each is recorded in the supplementary material. Second, when an item fits two categories, the payer’s identity takes precedence; a government-funded enterprise collaboration, for example, is coded A. Third, a vendor’s label of “commercial” is not sufficient for category D; without an explicit production disclosure, enterprise revenue is coded C. Fourth, items that cannot be classified are coded U and reported rather than forced into a category.

The third rule could bias results toward our conclusion, because undisclosed production use would be coded as exploration. We therefore apply an upper-bound check that treats all enterprise revenue (categories C and D) as production use and ask whether government and research payers (A and B) would still dominate. Quantum sensing, networking, and security revenue reported by IonQ and Infleqtion is noted separately from quantum computing revenue.

\subsection{Other Indicators}

We also record remaining performance obligations or backlog, customer concentration, and cash runway. Runway is defined as period-end cash and investments divided by annualized cash burn, measured as operating cash outflow plus capital expenditure where disclosed. The classification sheet, logical-qubit evidence table, runway calculation, and roadmap record are provided as supplementary material.

\section{Findings}

\subsection{Even Logical Qubits Are Not Comparable}

Physical qubit counts are a poor guide to capability. D-Wave’s Advantage2 annealer has more than 4,400 qubits but is not a gate-model computer; IBM’s 1,121-qubit Condor processor was not deployed as a product; and Quantinuum’s Helios, with 98 physical qubits, has produced more logical qubits than either. Logical-qubit counts are a better indicator, but Table IV shows that they are not comparable either.

The largest logical-qubit demonstrations reported to date rely on postselection or error detection. On Helios, Quantinuum encoded 48 logical qubits in concatenated distance-4 codes and reported performance beyond break-even on benchmarks that discard runs with detected errors; a 94-logical-qubit configuration in the same work used distance-2 error detection \cite{dasu}. The Harvard–\allowbreak MIT–\allowbreak QuEra collaboration operated up to 96 distance-4 logical qubits simultaneously in deep circuits that also used postselection \cite{bluvstein}. IBM’s July 2026 demonstration of 70 logical qubits encoded a 70-qubit circuit on 97 physical qubits in a spacetime error-detecting code and discarded runs with nonzero syndromes \cite{martiel}. Infleqtion’s 30 logical qubits, encoded in blocks of eight atoms, likewise combined error detection with postselection \cite{infqblog}.

By contrast, demonstrations of active correction without postselection involve one or two logical qubits. Quantinuum’s [[20,2,6]] Helix code preserved two logical qubits over 20 rounds of error correction and outperformed unencoded baselines without postselection \cite{helix}. Below-threshold operation, in which logical errors fall as code distance grows, has been shown for single logical-qubit memories: by Google on a distance-7 surface code \cite{willow}, by the Harvard–\allowbreak MIT–\allowbreak QuEra collaboration on a distance-5 surface code \cite{bluvstein}, and by Quantinuum on color codes of distance 3, 5, and 7 on its commercial Helios system \cite{lavasani}.

The pattern is a trade-off among count, distance, and postselection. The largest counts come from detection or postselection, while active, scalable correction remains small. On the technical lens, no platform has reached T4, and T3 has been reached only with single logical-qubit memories.

\begin{table*}[!t]
\centering
\caption{Logical-Qubit Evidence}
\footnotesize
\begin{tabularx}{\textwidth}{>{\raggedright\arraybackslash\hsize=1.050\hsize}X>{\raggedright\arraybackslash\hsize=1.050\hsize}X>{\raggedright\arraybackslash\hsize=1.050\hsize}X>{\raggedright\arraybackslash\hsize=1.400\hsize}X>{\raggedright\arraybackslash\hsize=1.050\hsize}X>{\raggedright\arraybackslash\hsize=0.700\hsize}X>{\raggedright\arraybackslash\hsize=0.700\hsize}X}
\toprule
\textbf{Demonstration} & \textbf{Physical $\rightarrow$ logical} & \textbf{Code, distance} & \textbf{Error-correction type} & \textbf{System} & \textbf{Level} & \textbf{Source} \\
\midrule
Quantinuum Helios, iceberg codes & 98 $\rightarrow$ 48 (about 2:1) & Concatenated iceberg, d = 4 & Correction; benchmarks postselected & Commercial & T1 & \cite{dasu} \\
Quantinuum Helios, detection & 98 $\rightarrow$ 94 & Iceberg, d = 2 & Error detection & Commercial & T1 & \cite{dasu} \\
IBM and University of Chicago & 97 $\rightarrow$ 70 & Spacetime error-detecting code & Error detection with postselection & IBM processor & T1 & \cite{martiel} \\
Infleqtion Sqale & 80 $\rightarrow$ 30 (8:3) & [[8,3,3]] blocks & Error detection and loss correction with postselection & Commercial & T1 & \cite{infqblog} \\
Harvard–\allowbreak MIT–\allowbreak QuEra, high-rate codes & Up to 96 active (about 2.7:1) & [[16,6,4]], d = 4 & Postselected deep circuits & Research & T1 & \cite{bluvstein} \\
Quantinuum Helios, Helix code & 52 $\rightarrow$ 2 (20 data, 32 ancilla) & [[20,2,6]], d = 6 & Active correction, no postselection & Commercial & T2 & \cite{helix} \\
Quantinuum Helios, color code & 1 logical & Color code, d = 3, 5, 7 & Below threshold & Commercial & T3 & \cite{lavasani} \\
Harvard–\allowbreak MIT–\allowbreak QuEra, surface code & 1 logical & d = 5 vs. d = 3 & Below threshold, no postselection & Research & T3 & \cite{bluvstein} \\
Google Willow, surface code & 1 logical & d = 7 & Below threshold, no postselection & Research & T3 & \cite{willow} \\
\bottomrule
\end{tabularx}
\end{table*}

\subsection{Speedup Evidence Is Strongest Where Commercial Value Is Furthest Away}

Table V grades problem classes on the application lens. The strongest evidence concerns factoring and discrete logarithms (A3) and the simulation of quantum systems (A2). Factoring threatens current public-key cryptography rather than creating a market; a 2025 estimate suggests that RSA-2048 could be factored in about a week with fewer than one million noisy physical qubits under stated assumptions \cite{gidney}. Quantum simulation of molecules and materials, such as catalysts, battery materials, and high-temperature superconductors, is the most promising commercial application, but its exponential speedup is strongly supported rather than proven, and it requires fault-tolerant hardware. Quadratic speedups, such as Grover search, are likely to be erased by error-correction overhead on early fault-tolerant machines \cite{babbush}, and linear-algebra algorithms face input-output bottlenecks and classical dequantization \cite{tang}.

Combinatorial optimization, the application vendors promote most often, has the weakest evidence (A0): no study has shown a scalable speedup over the best classical heuristics. Even D-Wave’s most prominent beyond-classical claim, published in 2025, concerns simulating magnetic materials rather than optimization \cite{dwavesci}, and a 2026 tensor-network method has challenged that claim \cite{flatiron}. The implication is uncomfortable for current valuations: the application class closest to today’s sales has the weakest evidence, while the class with the strongest commercial promise depends on hardware that does not yet exist.

\begin{table*}[!t]
\centering
\caption{Application Evidence by Problem Class}
\footnotesize
\begin{tabularx}{\textwidth}{>{\raggedright\arraybackslash\hsize=1.111\hsize}X>{\raggedright\arraybackslash\hsize=1.111\hsize}X>{\raggedright\arraybackslash\hsize=1.111\hsize}X>{\raggedright\arraybackslash\hsize=0.556\hsize}X>{\raggedright\arraybackslash\hsize=1.111\hsize}X}
\toprule
\textbf{Problem class} & \textbf{Examples} & \textbf{Evidence of speedup} & \textbf{Level} & \textbf{Commercial status} \\
\midrule
Factoring and discrete logarithms (Shor) & RSA, elliptic-curve cryptography & Superpolynomial over best known classical algorithms & A3 & A threat, not a market; drives cryptographic migration \\
Quantum-system simulation & Catalysts, batteries, materials & Strong theoretical, superpolynomial & A2 & Most promising; requires fault tolerance \\
Unstructured search (Grover) & Search subroutines & Quadratic; likely offset by overhead & A1 & Unlikely to add early value \\
Linear algebra (HHL-type) & Machine learning, finance & Conditional; input-output limits; dequantization & A1 & Often overstated \\
Combinatorial optimization (QAOA, annealing) & Logistics, scheduling, portfolios & No credible evidence & A0 & Most promoted; weakest evidence \\
\bottomrule
\end{tabularx}
\end{table*}

\subsection{Revenue Is Real, but Not Advantage-Driven}

Combined third-quarter revenue across the seven firms was about US\$209 million. IonQ alone reported US\$173.8 million, of which US\$83.5 million came from SkyWater Technology, a semiconductor foundry it acquired in July 2026 \cite{ionq}. D-Wave’s December 2026 agreement to acquire Davidson Technologies, a defense engineering contractor whose expected annual revenue exceeds US\$100 million, points in the same direction \cite{dwavedav}. Excluding acquired non-quantum businesses, quantum revenue is far smaller and, for most firms, volatile from quarter to quarter.

Reported commercial shares are not a reliable guide to enterprise demand, because firms define “commercial” differently (Table VI). IonQ defines commercial revenue as revenue from all customers other than the U.S. government, explicitly including universities \cite{ionq}. IQM reports that its revenue for the first nine months of 2026 came entirely from commercial contracts without public funding or grants, yet its buyers are national supercomputing centers and laboratories, and system acceptance depends on public-sector procurement processes \cite{iqm}. D-Wave reports that 48\% of its more than 100 customers are commercial enterprises, which is a share of customers rather than of revenue \cite{dwave}.

Reclassifying revenue by buyer purpose yields a consistent picture (Table VII). Infleqtion, IQM, Rigetti, and Xanadu derive most revenue from governments and research institutions. About 85\% of Infleqtion’s third-quarter revenue came from the United States, led by NASA and defense contracts \cite{infq}; Rigetti’s full-year guidance depends on the acceptance of a system by India’s Centre for Development of Advanced Computing, a government institution \cite{rigetti}; and a single customer accounted for 81\% of Xanadu’s third-quarter revenue \cite{xanadu}. Quantinuum and D-Wave have the largest exploratory enterprise components: Quantinuum through a multi-year cloud contract with a global financial institution and work with pharmaceutical and energy companies \cite{qtnm}, and D-Wave through professional services and cloud access. Among the seven firms, only D-Wave discloses enterprise production applications, such as network optimization at NTT DOCOMO. Production applications accounted for 37.3\% of its first-half 2026 cloud revenue, about US\$1.3 million and roughly a fifth of its first-half revenue \cite{dwaveq2}. D-Wave is therefore the firm closest to level B2, although the amount remains small.

The upper-bound check does not change the picture for most of the sample. For Infleqtion, IQM, Rigetti, and Xanadu, the disclosed payers are governments, national laboratories, and research institutions, so A and B dominate even if every enterprise item were production use. Only for Quantinuum and D-Wave could enterprise revenue be the largest category under the upper bound. IonQ does not disclose revenue by payer type, and its broad commercial definition leaves much of its quantum revenue unclassifiable from public documents. Across the sample, disclosed production revenue is marginal: D-Wave’s US\$1.3 million over the first half of 2026, or roughly US\$0.65 million a quarter, compares with about US\$125 million of third-quarter revenue for the seven firms excluding acquired non-quantum businesses, a figure that also includes quantum sensing, networking, and security.

This finding reconciles our evidence with McKinsey’s observation that 72\% of the 162 quantum computing users it analyzed are majority privately owned \cite{mck}. That figure counts organizations, not payments. Private firms tend to access quantum computers through the cloud, while public institutions tend to buy on-premises systems. Because a single system sale can exceed many years of cloud spending, participation can be predominantly private while revenue remains predominantly public. Participation and payment must be measured separately.

\begin{table*}[p]
\centering
\caption{How Firms Report “Commercial” Revenue}
\footnotesize
\begin{tabularx}{\textwidth}{>{\raggedright\arraybackslash\hsize=0.571\hsize}X>{\raggedright\arraybackslash\hsize=1.429\hsize}X>{\raggedright\arraybackslash\hsize=1.143\hsize}X>{\raggedright\arraybackslash\hsize=0.857\hsize}X}
\toprule
\textbf{Firm} & \textbf{Disclosed “commercial” measure} & \textbf{Who actually pays} & \textbf{Implication} \\
\midrule
IonQ & Commercial revenue covers all customers other than the U.S. government, including universities & Universities, foreign government-funded entities, enterprises & “Commercial” is not the same as enterprise \\
IQM & All nine-month revenue from commercial contracts without public funding or grants & National supercomputing centers and laboratories & No grants does not mean non-government buyers \\
D-Wave & 48\% of more than 100 customers are commercial & Enterprises, research institutions, governments & A customer share is not a revenue share \\
\bottomrule
\end{tabularx}
\end{table*}

\begin{table*}[p]
\centering
\caption{Preliminary Purpose-Based Classification, Third Quarter of 2026}
\footnotesize
\begin{tabularx}{\textwidth}{>{\raggedright\arraybackslash\hsize=0.625\hsize}X>{\raggedright\arraybackslash\hsize=0.938\hsize}X>{\raggedright\arraybackslash\hsize=1.562\hsize}X>{\raggedright\arraybackslash\hsize=0.938\hsize}X>{\raggedright\arraybackslash\hsize=0.938\hsize}X}
\toprule
\textbf{Firm} & \textbf{Q3 2026 revenue} & \textbf{Main disclosed payers} & \textbf{Dominant categories} & \textbf{Disclosed production use} \\
\midrule
IonQ & US\$173.8m (US\$90.3m excluding foundry) & DARPA, AFRL, a U.S. university, SDT, Congruity360 & N about half; quantum revenue mainly A and B, including sensing and security & None disclosed \\
Quantinuum & US\$9.05m & Global financial institution (cloud), pharmaceutical firm, GE Vernova, DARPA, DOE, Singapore, RIKEN & C and A & None disclosed \\
Infleqtion & US\$9.1m & NASA, defense, Japan Moonshot, UK NQCC & A, largely sensing & None \\
IQM & \texteuro{}8.9m & National HPC centers, national laboratories, CSC LUMI AI Factory & A and B & None \\
D-Wave & US\$4.5m & More than 100 customers; services and cloud & C, some D & NTT DOCOMO; Fortune 100 contract \\
Rigetti & US\$1.4m & C-DAC (India), research institutes & A and B & None \\
Xanadu & US\$1.3m & DARPA QBI and partners; one customer 81\% & A & None \\
\bottomrule
\end{tabularx}
\end{table*}

\subsection{A Funding Gap Between Fault Tolerance and Revenue}

The firms are well funded for now. At the end of September 2026, and including IonQ’s October equity raise of US\$2.0 billion, they held about US\$7.8 billion in cash and investments (Table VIII). The common view that the industry is constrained by demand rather than capital is accurate for the next few years but incomplete. At current burn rates, the firms consume about US\$2.4 billion a year, which gives an aggregate runway of about 3.3 years and a median firm runway of 3.5 years. IQM’s own estimate extends only to the second quarter of 2028 \cite{iqm}, and IonQ accounts for more than half of total burn.

Set against the timelines in Section VII, these runways reach the fault-tolerance milestones vendors target for around 2029 but not the scaled commercial revenue that is unlikely before 2033. The industry therefore faces a funding gap of roughly 2030 to 2033, after fault-tolerant prototypes appear but before revenue can sustain development. How this gap is financed, whether by equity markets, acquisitions of revenue-generating businesses, or governments, will shape the structure of the industry. The recent acquisitions of a foundry by IonQ and of a defense contractor by D-Wave can be read as attempts to buy revenue that bridges the gap.

\begin{table*}[p]
\centering
\caption{Cash Runway of the Sampled Firms}
\footnotesize
\begin{tabularx}{\textwidth}{>{\raggedright\arraybackslash\hsize=0.714\hsize}X>{\raggedright\arraybackslash\hsize=1.071\hsize}X>{\raggedright\arraybackslash\hsize=0.714\hsize}X>{\raggedright\arraybackslash\hsize=0.714\hsize}X>{\raggedright\arraybackslash\hsize=1.786\hsize}X}
\toprule
\textbf{Firm} & \textbf{Cash and investments} & \textbf{Annual burn (est.)} & \textbf{Runway (years)} & \textbf{Basis} \\
\midrule
IonQ & US\$3.7b (incl. Oct. raise) & US\$1.33b & 2.8 & Q3 free cash flow $\times$ 4 \\
Quantinuum & US\$1.94b & US\$0.39b & 4.9 & Nine-month free cash flow, annualized \\
Infleqtion & US\$0.53b & US\$0.09b & 6.2 & Q3 free cash flow $\times$ 4; excludes withheld taxes \\
D-Wave & US\$0.50b & US\$0.15b & 3.5 & Nine-month operating outflow, annualized \\
Rigetti & US\$0.50b & US\$0.12b & 4.0 & Year-to-date cash decline, annualized \\
IQM & \texteuro{}0.26b (about US\$0.30b) & About US\$0.20b & 1.5 & Implied by company runway estimate (to Q2 2028) \\
Xanadu & US\$0.29b & US\$0.11b & 2.7 & Q3 cash decline $\times$ 4 \\
Total & About US\$7.8b & About US\$2.4b & 3.3 (median 3.5) & — \\
\bottomrule
\end{tabularx}
\end{table*}

\subsection{Governments as Buyers and as Investors}

Governments fill the gap in two distinct roles that are often conflated. As buyers, governments and national laboratories purchase systems and commission development. DARPA’s Quantum Benchmarking Initiative funds and evaluates vendors, and in October 2026 it advanced Atom Computing, Diraq, IBM, and IonQ to its final stage, each with potential funding of up to US\$300 million, joining Microsoft and PsiQuantum \cite{darpa}. National supercomputing centers in Europe, the United States, India, and Japan buy on-premises systems, and NASA and defense agencies fund sensing and computing development. This role fits the literature on public procurement for innovation, in which governments act as lead customers that create early demand for technologies the market will not yet buy \cite{edquist}.

As investors, governments took on a role that was new to the quantum industry in 2026. The U.S. Department of Commerce’s CHIPS letters of intent, worth US\$2.013 billion across nine firms, exchange funding for minority equity stakes \cite{chips}. Sixty-eight percent of the total, US\$1.375 billion, went to wafer fabrication, led by US\$1.0 billion for IBM’s quantum foundry subsidiary, while six hardware firms across four modalities received US\$100 million each, in effect an option portfolio over competing technologies. Definitive agreements signed in September 2026, such as Rigetti’s award of up to US\$100 million, convert these letters into milestone-based disbursements \cite{rigetti}. This role fits the literature on the entrepreneurial state, in which the state bears early risk and claims a share of the upside \cite{mazzucato}.

Distinguishing the roles matters because they create different incentives and risks. Purchases create demand signals and reference customers. Equity stakes create shareholders whose holdings may later be sold, adding supply to already volatile stocks, and whose financial interest in a firm’s survival may complicate later procurement decisions. For managers, government purchases remain the most reliable near-term revenue source; for policymakers, the question is whether these instruments can be sustained through the 2030–2033 gap.

\section{A Three-Phase Commercialization Path}

Vendor roadmaps converge on a three-phase path. In the first phase, to about 2028, governments and research institutions remain the main buyers, and enterprises explore through cloud access. In the second phase, from about 2029 to 2033, the first fault-tolerant machines, such as IBM’s Starling, which targets about 200 logical qubits \cite{atlas}, come online, and narrow scientific advantage may appear in chemistry and materials simulation. In the third phase, after about 2033, cross-industry and scalable commercial revenue may emerge; DARPA’s Quantum Benchmarking Initiative uses 2033 as its point for validating utility-scale systems.

These dates are vendor claims, and the firms’ own track records argue for discounting them (Table IX). Rigetti reached a 99.5\% median two-qubit fidelity on its 108-qubit system about two quarters after its earlier target, moved its next target of a 150-qubit system at 99.7\% from the end of 2026 to a 300-qubit system in mid-2028, and moved its 1,000-qubit system from the end of 2027 to about 2029 \cite{rigetti,ewrigetti}. Xanadu moved its fault-tolerance milestone from 2028 to 2028–2029 and clarified that its year-end 2026 loss target refers to the beginning of 2027 \cite{xanaduq1,xanaduaug,xanaducall}. Infleqtion exceeded its 2026 logical-qubit count, but its original target of ten logical qubits with error correction became thirty with error detection \cite{pqinfq}. Observed slippage ranges from none to about two years, so managers should treat vendor dates as the earliest plausible dates and add a planning buffer of at least one to two years.

Five conditions must hold for the path to complete: scalable error correction with logical qubits, the only hard gate; manufacturing and engineering scale-up of wiring, cryogenics, control electronics, and yield; algorithms with verifiable superpolynomial speedup whose input-output costs do not cancel the advantage; software stacks that integrate quantum processors with high-performance computing; and demand, which during the transition must come largely from governments.

\begin{table*}[p]
\centering
\caption{Roadmap Track Record}
\footnotesize
\begin{tabularx}{\textwidth}{>{\raggedright\arraybackslash\hsize=0.667\hsize}X>{\raggedright\arraybackslash\hsize=1.333\hsize}X>{\raggedright\arraybackslash\hsize=1.000\hsize}X>{\raggedright\arraybackslash\hsize=1.000\hsize}X>{\raggedright\arraybackslash\hsize=1.000\hsize}X}
\toprule
\textbf{Firm} & \textbf{Milestone} & \textbf{Earlier target} & \textbf{Status, Dec. 2026} & \textbf{Change} \\
\midrule
Rigetti & 99.5\% median two-qubit fidelity, 108 qubits & End of Q1 2026 & Achieved Q3 2026 & About two quarters late \\
Rigetti & Next system at 99.7\% median fidelity & 150+ qubits by end of 2026 & 300+ qubits by mid-2028 & About 1.5 years later \\
Rigetti & About 1,000-qubit system & End of 2027 & In about three years (about 2029) & About two years later \\
Xanadu & Fault-tolerance milestone & 2028 & 2028–2029 & Up to one year later \\
Xanadu & System loss of 10.2 times threshold & End of 2026 & Beginning of 2027 & About one quarter later \\
Infleqtion & 2026 logical-qubit target & 10 with error correction & 30 with error detection & Count exceeded; requirement relaxed \\
\bottomrule
\end{tabularx}
\end{table*}

\section{Managerial Implications}

\subsection{For Technology Managers Evaluating Vendors}

Table X provides ten questions for evaluating vendor claims. To show how they work, we apply them to four recent announcements. IBM’s 70 logical qubits and Infleqtion’s 30 logical qubits both fail question 3: each relied on error detection with postselection rather than active correction \cite{martiel,infqblog}. Quantinuum’s 94 logical qubits fail question 2: they were encoded at distance 2, which detects but cannot correct errors \cite{dasu}. D-Wave’s more than 4,400 qubits fail question 6: they are annealing qubits, not gate-model qubits. None of these claims is false; each is incomplete in a way the checklist exposes.

\begin{table*}[!t]
\centering
\caption{Ten Questions for Evaluating Quantum Vendor Claims}
\footnotesize
\begin{tabularx}{\textwidth}{>{\raggedright\arraybackslash\hsize=0.214\hsize}X>{\raggedright\arraybackslash\hsize=1.500\hsize}X>{\raggedright\arraybackslash\hsize=1.286\hsize}X}
\toprule
\textbf{\#} & \textbf{Question} & \textbf{Why it matters} \\
\midrule
1 & Are the qubits physical or logical? & Physical counts do not measure capability \\
2 & What is the code distance? & A distance-2 code detects but cannot correct errors \\
3 & Is correction active, postselected, or detection only? & Postselection does not scale \\
4 & Is the logical error rate below the physical rate, and does it fall with distance? & Defines below-threshold operation \\
5 & Was it shown on hardware or in simulation, on a commercial or research system? & Simulations and laboratory systems are not products \\
6 & Is it a gate-model computer or an annealer? & Annealers are limited to Ising-type problems \\
7 & Against which classical baseline is a speedup claimed, including data input and output? & Weak baselines overstate advantage \\
8 & What share of revenue comes from governments and research institutions? & Indicates reliance on public demand \\
9 & How many customers use the system in production rather than in pilots? & Separates exploration from adoption \\
10 & Has the vendor met its past roadmap milestones? & Calibrates confidence in future dates \\
\bottomrule
\end{tabularx}
\end{table*}

\subsection{For R\&D and Strategy Managers}

The evidence supports a staged posture. Today, modest exploratory engagement, such as cloud access, small pilots, and training a few employees to read the technical literature, is appropriate for organizations whose problems fall in simulation-heavy domains such as chemicals, materials, and pharmaceuticals. Large production commitments should wait until vendors demonstrate T3-level error correction at multi-logical-qubit scale and an A2 application shows advantage end to end. Organizations whose main interest is optimization should be especially cautious, because that is where the evidence is weakest.

\subsection{For Policymakers}

Governments are already the industry’s main buyers and, since 2026, significant shareholders. The funding gap of roughly 2030 to 2033 suggests that policy should favor instruments tied to verifiable technical milestones, such as DARPA’s benchmarking model, over open-ended equity support, and should keep procurement decisions separate from the state’s financial interest in the firms it partly owns.

\subsection{For Suppliers}

Every modality requires cryogenics, radio-frequency and control electronics, advanced packaging, and wafer fabrication, which received 68\% of U.S. CHIPS quantum commitments. Component suppliers, including those in semiconductor-manufacturing economies such as Taiwan, can benefit regardless of which modality prevails.

\subsection{Post-Quantum Cryptography Migration}

For most organizations, the earliest certain impact of quantum computing is not a new capability but a threat. Shor’s algorithm breaks RSA and elliptic-curve cryptography, and adversaries can harvest encrypted data today to decrypt it later. NIST published post-quantum standards in 2024 \cite{fips} and has proposed deprecating RSA and elliptic-curve algorithms by 2030 and disallowing them by 2035 \cite{nistir}.

Two events in late 2026 changed the timing logic. On November 30, Anthropic published theoretical results describing a quantum algorithm that solves some structured-lattice problems in quasi-polynomial time; independent analyses concluded that, against the parameters of the standardized ML-KEM and ML-DSA schemes, the attack is far more expensive than existing attacks, so current standards remain secure \cite{cloudflare}. On December 2, the U.S. Office of the National Cyber Director, the National Security Agency, and the Cybersecurity and Infrastructure Security Agency stated that U.S. AI companies had disclosed discoveries affecting the security of some cryptography in use; they assessed that these advances did not pose an immediate and widespread threat but urged accelerated upgrades, without naming the companies, discoveries, or algorithms \cite{joint}. Cloudflare subsequently advanced its target for full post-quantum protection from 2029 to 2027 \cite{cloudflare}.

The managerial implication is that cryptographic migration should no longer be timed to quantum hardware milestones, because cryptanalytic capability can also advance through AI-assisted research. Organizations should inventory their cryptographic assets, prioritize long-lived sensitive data that is most exposed to harvest-now-decrypt-later attacks, deploy hybrid schemes at the highest standardized security level, and build crypto-agility so that algorithms can be replaced in weeks rather than years. Migration may also become a revenue channel for quantum firms with security businesses, such as IonQ, although it is too early to measure.

\section{Limitations and Future Research}

The analysis is a snapshot of a fast-moving industry as of December 2026; figures will change, and the dataset is provided so that the analysis can be updated. Most data are self-reported by firms with incentives to present progress favorably. The sample covers only listed pure-play firms with sufficient disclosure and excludes large technology companies and private firms that account for much of the technical progress. Revenue was classified by a single author from partial disclosures, so the article reports dominant categories rather than dollar allocations and applies an upper-bound check; future work could allocate revenue at the contract level with multiple coders and track the classification over time to observe whether production revenue grows as fault tolerance approaches. Finally, the readiness levels are ordinal and judgment-based, and validating them against later commercial outcomes is a natural next step.

\section{Conclusion}

Quantum computing revenue is real, but it is not yet driven by quantum advantage. Governments and research institutions remain the main payers, even logical-qubit counts require careful reading, and today’s cash covers the path to fault-tolerant prototypes but not to scaled commercial revenue. Managers who read vendor claims through technical, application, and business evidence, rather than through qubit counts and market forecasts, can engage the technology at the right pace. They should also begin cryptographic migration now, regardless of when the first fault-tolerant machine arrives.

\section*{Acknowledgment}
The author used Claude (Anthropic), a generative AI system, to assist with literature and source searches, verification of figures against public filings, outlining, drafting and language editing of the manuscript text, preparation of the tables and Fig.~1, and preparation of the supplementary workbook. All content was reviewed, checked against primary sources, and revised by the author, who takes full responsibility for the article. The article discusses research published by Anthropic; the author has no affiliation with Anthropic. This research received no specific grant from any funding agency in the public, commercial, or not-for-profit sectors.

\section*{Declaration of Competing Interest}

The author declares no conflict of interest.


\begin{thebibliography}{99}
\bibitem{chips}
National Institute of Standards and Technology, “Department of Commerce announces letters of intent with 9 companies for \$2 billion to accelerate U.S. leadership in quantum computing,” May 21, 2026. [Online]. Available: \url{https://nist.gov/news-events/news/2026/05/department-commerce-announces-letters-intent-9-companies-2-billion}
\bibitem{mck}
McKinsey \& Company, “Quantum Technology Monitor 2026: A commercial tipping point,” Apr. 2026. [Online]. Available: \url{https://www.mckinsey.com/capabilities/mckinsey-technology/our-insights/mckinsey-quantum-technology-monitor-2026-a-commercial-tipping-point}
\bibitem{qedc}
Quantum Economic Development Consortium (QED-C), “State of the global quantum industry 2026,” SRI International, Apr. 2026. [Online]. Available: \url{https://quantumconsortium.org/global-quantum-computing-market-to-double/}
\bibitem{bhasin}
A. Bhasin and M. Tripathi, “Quantum computing at an inflection point: Are we ready for a new paradigm,” IEEE Trans. Eng. Manag., vol. 70, no. 7, pp. 2546–2557, 2023, doi: 10.1109/TEM.2021.3103904.
\bibitem{sood}
S. Sood and Pooja, “Quantum computing review: A decade of research,” IEEE Trans. Eng. Manag., vol. 71, pp. 6662–6676, 2024.
\bibitem{gercek}
A. A. Gercek and Z. C. Seskir, “Navigating the quantum divide(s),” IEEE Eng. Manag. Rev., vol. 53, no. 6, pp. 168–193, 2025, doi: 10.1109/EMR.2025.3547927.
\bibitem{purohit}
A. Purohit, M. Kaur, Z. C. Seskir, M. T. Posner, and A. Venegas-Gomez, “Building a quantum-ready ecosystem,” IET Quantum Commun., vol. 5, no. 1, pp. 1–18, 2024, doi: 10.1049/qtc2.12072.
\bibitem{teitsma}
M. Teitsma, I. Ahmed, and J. van Velzen, “Quantum organisational readiness levels,” arXiv:2502.16489, Feb. 2025.
\bibitem{qcsa}
G. Sarin, Y. S. Reddy, and M. Sarin, “Leveraging quantum computing business applications: A B-SLR approach and future research directions,” EPJ Quantum Technol., vol. 13, Art. no. 28, 2026, doi: 10.1140/epjqt/s40507-026-00475-1.
\bibitem{oecd}
OECD, “Building business readiness for quantum computing: Key barriers and support mechanisms,” OECD Digital Economy Papers, no. 383, OECD Publishing, Paris, Mar. 2026, doi: 10.1787/ee847e5f-en.
\bibitem{cmr}
A. Burden, C. Dukatz, S. Ramesh, and L. Converso, “How to get ready for quantum,” California Management Review Insight, May 29, 2026. [Online]. Available: \url{https://cmr.berkeley.edu/2026/05/how-to-get-ready-for-quantum/}
\bibitem{atlas}
Analysis Atlas Research Team, “Quantum computing market readiness: The honest scoreboard,” Analysis Atlas, Jul. 2026, updated Oct. 2026. [Online]. Available: \url{https://analysis-atlas.com/research/quantum-computing-market-readiness-assessment/}
\bibitem{googleotoc}
Google Quantum AI and Collaborators, “Observation of constructive interference at the edge of quantum ergodicity,” Nature, vol. 646, pp. 825–830, 2025, doi: 10.1038/s41586-025-09526-6.
\bibitem{babbush}
R. Babbush, J. R. McClean, M. Newman, C. Gidney, S. Boixo, and H. Neven, “Focus beyond quadratic speedups for error-corrected quantum advantage,” PRX Quantum, vol. 2, no. 1, Art. no. 010103, 2021.
\bibitem{tang}
E. Tang, “A quantum-inspired classical algorithm for recommendation systems,” in Proc. 51st Annu. ACM SIGACT Symp. Theory Comput. (STOC), 2019, pp. 217–228.
\bibitem{dasu}
S. Dasu et al., “Computing with many encoded logical qubits beyond break-even,” arXiv:2602.22211, Feb. 2026.
\bibitem{bluvstein}
D. Bluvstein et al., “A fault-tolerant neutral-atom architecture for universal quantum computation,” Nature, vol. 649, no. 8095, pp. 39–46, 2026, doi: 10.1038/s41586-025-09848-5.
\bibitem{martiel}
S. Martiel et al., “Sampling hard circuits with verifiably high fidelity,” arXiv:2607.25941, Jul. 2026.
\bibitem{infqblog}
Infleqtion, “Demonstration of 30 logical qubits on Sqale,” Sep. 2026. [Online]. Available: \url{https://infleqtion.com/blog/demonstration-of-30-logical-qubits-on-sqale/}
\bibitem{helix}
N. Berthusen et al., “Experimental validation of a compact fault-tolerant architecture for trapped ions,” arXiv:2609.03194, Sep. 2026.
\bibitem{willow}
Google Quantum AI and Collaborators, “Quantum error correction below the surface code threshold,” Nature, vol. 638, no. 8052, pp. 920–926, 2025, doi: 10.1038/s41586-024-08449-y.
\bibitem{lavasani}
A. Lavasani et al., “Quantum error correction well below the color code threshold,” arXiv:2610.24077, Oct. 2026.
\bibitem{gidney}
C. Gidney, “How to factor 2048 bit RSA integers with less than a million noisy qubits,” arXiv:2505.15917, May 2025.
\bibitem{dwavesci}
A. D. King et al., “Beyond-classical computation in quantum simulation,” Science, vol. 388, no. 6743, pp. 199–204, 2025, doi: 10.1126/science.ado6285.
\bibitem{flatiron}
J. Tindall, A. F. Mello, M. Fishman, E. M. Stoudenmire, and D. Sels, “Dynamics of disordered quantum systems with two- and three-dimensional tensor networks,” Science, May 2026; preprint arXiv:2503.05693.
\bibitem{ionq}
IonQ, Inc., “IonQ third quarter 2026 financial results,” Form 8-K, Exhibit 99.1, Nov. 2026. [Online]. Available: \url{https://www.sec.gov/Archives/edgar/data/0001824920/000119312526449779/ionq-ex99_1.htm}
\bibitem{dwavedav}
D-Wave Quantum Inc., press release on the agreement to acquire Davidson Technologies, Form 8-K, Exhibit 99.1, Dec. 8, 2026. [Online]. Available: \url{https://www.sec.gov/Archives/edgar/data/0001907982/000190798226000194/exhibit991pressrelease1.htm}
\bibitem{iqm}
IQM Quantum Computers, “Q3 2026 interim report,” Form 6-K, Exhibit 99.1, Nov. 2026. [Online]. Available: \url{https://www.sec.gov/Archives/edgar/data/0002113060/000119312526448359/iqmx-ex99_1.htm}
\bibitem{dwave}
D-Wave Quantum Inc., “D-Wave reports third quarter 2026 results,” Form 8-K, Exhibit 99.1, Nov. 2026. [Online]. Available: \url{https://www.sec.gov/Archives/edgar/data/0001907982/000190798226000180/qbts-20261110xexx991.htm}
\bibitem{infq}
Infleqtion, Inc., third quarter 2026 financial results, press release, Nov. 2026.
\bibitem{rigetti}
Rigetti Computing, Inc., “Rigetti releases Q3 2026 financial results, reports improved fidelity on 108-qubit system,” press release, Nov. 10, 2026.
\bibitem{xanadu}
24/7 Wall St., “Xanadu Quantum Q3 2026: Revenue missed by 53\% as losses widen,” Nov. 12, 2026.
\bibitem{qtnm}
Quantinuum, “Third quarter 2026 earnings press release,” Form 8-K, Nov. 2026. [Online]. Available: \url{https://www.sec.gov/Archives/edgar/data/0002110105/000162828026071000/q32026earningspressrelease.htm}
\bibitem{dwaveq2}
D-Wave Quantum Inc., “D-Wave reports second quarter 2026 results,” Form 8-K, Exhibit 99.1, Aug. 6, 2026. [Online]. Available: \url{https://www.sec.gov/Archives/edgar/data/0001907982/000190798226000127/qbts-20260806xexx991.htm}
\bibitem{darpa}
DARPA, “Four more teams enter Quantum Benchmarking Initiative’s final stage,” Oct. 7, 2026. [Online]. Available: \url{https://darpa.mil/news/2026/four-more-teams-enter-quantum-benchmarking-initiative-final-stage}
\bibitem{edquist}
C. Edquist and J. M. Zabala-Iturriagagoitia, “Public procurement for innovation as mission-oriented innovation policy,” Res. Policy, vol. 41, no. 10, pp. 1757–1769, 2012, doi: 10.1016/j.respol.2012.04.022.
\bibitem{mazzucato}
M. Mazzucato, The Entrepreneurial State: Debunking Public vs. Private Sector Myths. London, U.K.: Anthem Press, 2013.
\bibitem{ewrigetti}
Earnings Whispers, “Rigetti hits its fidelity milestone, but a revenue miss, rising burn and a delayed roadmap overshadow it,” Nov. 10, 2026.
\bibitem{xanaduq1}
MarketBeat, “Xanadu Quantum Technologies Q1 earnings call highlights,” 2026.
\bibitem{xanaduaug}
Xanadu Quantum Technologies, “Xanadu charts path to over 1,000 logical qubits by 2031,” press release, Aug. 31, 2026.
\bibitem{xanaducall}
MarketBeat, “Xanadu Quantum Technologies Q3 earnings call highlights,” Nov. 11, 2026.
\bibitem{pqinfq}
PostQuantum, “Infleqtion hits 30 logical qubits with error detection. Its original 2026 target called for error correction,” Sep. 24, 2026. [Online]. Available: \url{https://postquantum.com/industry-news/infleqtion-30-logical-qubits/}
\bibitem{fips}
National Institute of Standards and Technology, FIPS 203: Module-Lattice-Based Key-Encapsulation Mechanism Standard; FIPS 204: Module-Lattice-Based Digital Signature Standard; FIPS 205: Stateless Hash-Based Digital Signature Standard, Aug. 2024.
\bibitem{nistir}
National Institute of Standards and Technology, “Transition to post-quantum cryptography standards,” NIST IR 8547 (Initial Public Draft), Nov. 2024.
\bibitem{cloudflare}
Cloudflare, “Post-quantum cryptography is still safe,” Dec. 2026. [Online]. Available: \url{https://blog.cloudflare.com/pq-is-still-safe/}
\bibitem{joint}
Office of the National Cyber Director, National Security Agency, and Cybersecurity and Infrastructure Security Agency, “Joint statement on recent advances in cryptographic and cybersecurity capabilities,” Dec. 2, 2026. [Online]. Available: \url{https://www.nsa.gov/Press-Room/Press-Releases-Statements/Press-Release-View/Article/4662453/joint-statement-from-oncd-nsa-and-cisa-on-recent-advances-in-cryptographic-and/}
\end{thebibliography}
\end{document}